\documentclass[aps,prl,twocolumn,groupedaddress,showpacs,floatfix,superscriptaddress,longbibliography,10pt]{revtex4-2}
\usepackage{float}
\usepackage[utf8]{inputenc}
\usepackage[T1]{fontenc}
\usepackage{mathtools,amssymb,graphicx,units,bm}
\usepackage{soul} 
\usepackage[dvipsnames]{xcolor}
\usepackage[normalem]{ulem}
\usepackage{bbold} 
\usepackage{dcolumn}
\usepackage[version=4]{mhchem}
\usepackage{physics}%
\usepackage{silence}
\usepackage[plainpages=false,pdfpagelabels,colorlinks=true,linkcolor=red,urlcolor=PineGreen,citecolor=PineGreen,pdftitle={Haldane_Hostein_QMC},pdfauthor={SJTSM},pdfdisplaydoctitle=true,pdfduplex=DuplexFlipLongEdge]{hyperref}
\usepackage{orcidlink}

\newcommand{\prlsection}[1]{\noindent\textit{#1---}\hspace{0.25em}}
\newcommand{\beginsupplement}{%
        \setcounter{table}{0}
        \renewcommand{\thetable}{S\arabic{table}}%
        \setcounter{figure}{0}
        \renewcommand{\thefigure}{S\arabic{figure}}%
}

\def\s{\sigma}

\newcommand{\iv}{\mathbf{i}}
\newcommand{\jv}{\mathbf{j}}

\def\rm#1{\mathrm{#1}}
\def\bf#1{\mathbf{#1}}

\begin{document}

\setstcolor{red}
\title{Electron-Phonon-Driven Orbital Magnetism on Haldane Models}
 
\author{Sebasti\~ao dos A. Sousa-Júnior\,\orcidlink{0000-0002-4266-3780}}
\email{sebastiao.a.s.junior@gmail.com}
\affiliation{Instituto de Física, Universidade Federal do Rio de Janeiro, Rio de Janeiro, RJ, 21941-972, Brazil}

\author{Rubem~Mondaini\,\orcidlink{0000-0001-8005-2297}}
\affiliation{Department of Physics, University of Houston, Houston, Texas 77204, USA}
\affiliation{Texas Center for Superconductivity, University of Houston, Houston, Texas 77204, USA}

\author{\hspace{12cm}Thereza Paiva \orcidlink{0000-0002-4199-3809}}
\affiliation{Instituto de Física, Universidade Federal do Rio de Janeiro, Rio de Janeiro, RJ, 21941-972, Brazil}

\author{Tatiana G. Rappoport\,\orcidlink{0000-0002-1878-5956}}
\affiliation{International Iberian Nanotechnology Laboratory (INL), Av. Mestre José Veiga, 4715-330 Braga, Portugal}
\affiliation{Centro Brasileiro de Pesquisas Físicas (CBPF), Rua Dr Xavier Sigaud 150, Urca, 22290-180, Rio de Janeiro-RJ, Brazil}

\author{Tarik~P.~Cysne\,\orcidlink{0000-0002-3830-3571}}
\email{tarik.cysne@gmail.com}
\affiliation{Instituto de Física, Universidade Federal Fluminense, Niterói, Av. Litorânea sn 24210-340, RJ-Brazil}

\begin{abstract}
Orbital magnetism has been observed in a growing number of quantum materials, yet its theory for interacting systems still relies on approximations such as Hartree-Fock and dynamical mean-field theory. Here we compute the orbital magnetization with determinant quantum Monte Carlo, from unbiased real-space Green's functions, for the half-filled standard and modified Haldane models coupled to Holstein phonons. Although both models break time-reversal symmetry, neither is orbitally magnetized at weak coupling. Magnetism appears only when the electron-phonon coupling drives a charge-density-wave transition, which turns the standard model into an orbital antiferromagnet and the modified model into an orbital ferromagnet. The magnetization is largest at the onset of charge order and approaches the exact adiabatic limit at low phonon frequency. A Hubbard repulsion first enhances it, then destroys it by melting the charge order. These results set a benchmark for many-body theories of orbital magnetism.
\end{abstract}

\maketitle


\prlsection{Introduction} The magnetic phases of many conventional materials are primarily governed by electronic spin and driven by correlation effects. In more complex materials, however, the role of electronic orbital angular momentum (OAM) in magnetism has become increasingly recognized. Bilayer graphene \cite{Han2023, Geisenhof2021, Liu2019, Wang2026, Huang2026}, kagomé metals \cite{Gui2025, Liege2024, Li2024}, and some altermagnets \cite{Sorn2025, Chen2026} are examples of materials where orbital magnetism plays a crucial role in their underlying physics. All three classes of materials are also characterized by strong electronic correlations. Nevertheless, the interplay between orbital-ordered phases and electronic interactions remains poorly understood.

The \emph{modern theory of orbital magnetization} accounts for contributions from intersite electron hopping, enabling accurate calculations of orbital magnetism. Initially developed within the free-electron picture \cite{Thonhauser2005, Ceresoli2006, Xiao2005, Lee2026}, it was subsequently extended to interacting systems using frameworks such as Hartree–Fock theory \cite{Zhu2026, Liu2026, Kang2026, Hu2026}, dynamical mean-field theory \cite{Nourafkan2014, Acheche2019, Sjostrand2019}, and spin-density functional theory \cite{Shi2007, Vignale2026}. Although these approaches can, in some cases, provide useful intuition about interaction effects, they still struggle to fully capture electronic correlations \cite{LeBlanc2015, Schafer2021}. Consequently, they often fail to accurately describe phase transitions and many-body ground states \cite{Paris2007}. 

Quantum Monte Carlo simulations (QMC) enable the treatment of fluctuations in a numerically exact manner and are often used as a reliable benchmark for other approaches \cite{LeBlanc2015, Schafer2021}. Different formulations of QMC have been widely used to study electron-electron ({\it el-el}) \cite{Paiva2005, Tang2012}, electron-phonon ({\it el-ph}) \cite{Zhang2019, Costa2021, Costa2018, Chen2019}, and other forms of interactions \cite{Scalettar1991, Schattner2016, Assad1991}. They also provide access to a wide range of observables \cite{Santos2003, Becca2017}, critical behavior \cite{Assaad2013, Liu2022, Parisen2015}, and, more recently, topological indices \cite{Hohenadler2013, Rachel2018, Melo2023, SousaJr2026} in strongly correlated regimes. Nevertheless, QMC simulations have not yet been applied to the study of orbital magnetism in strongly correlated systems. 

Among the different types of interactions, {\it el-ph} coupling has long been studied because it is ubiquitous in materials and plays a central role in the emergence of several strongly correlated phases. A prominent example is the charge density wave (CDW), characterized by a spatially modulated electronic density that reduces the system's discrete translational symmetry \cite{Zhang2019, Costa2021, Costa2018, Chen2019}. This interaction may also drive superconductivity \cite{Li2024b, You2025} and loop-current order \cite{Tazai2023, Zhang2025}, and even alter the topological nature of the system \cite{SousaJr2026}. The ability of phonons to generate net electronic OAM and orbital accumulation by exploiting their chirality has recently attracted considerable attention \cite{Yao2026, Sato2026, Nabei2026}. Furthermore, {\it el-ph} coupling often coexists with {\it el-el} interactions. The impact of {\it el-el} interaction on orbital magnetization has also received attention in recent studies \cite{Zhu2026, Kang2026} especially due to their importance in understanding some twisted bilayer systems \cite{Liu2026, Wang2026}. 

Understanding how these interactions affect orbital properties in a genuinely strongly correlated regime has therefore become an important task, particularly in light of the emerging field of orbitronics \cite{Cysne2025, Jo2024, Burgos2024, Fukami2025}. In this work, we investigate how {\it el-ph} and {\it el-el} couplings modify orbital magnetism by combining determinant quantum Monte Carlo (DQMC) \cite{Blankenbecler1981,Hirsch1983,Hirsch1985,Scalettar1989,Santos2003,Assaad2008,Gubernatis16} with real-space calculations of site-resolved orbital magnetization based on the modern theory \cite{Bianco2013, Saati2026, Lage2026}. We consider two distinct fermionic models that exhibit orbital magnetism: the spinful versions of the standard \cite{Haldane1988} and modified \cite{Colomes2018, Zhou2020, Vila2019} Haldane models. The {\it el-ph} interaction is incorporated through the Holstein model \cite{Holstein1959}, and the {\it el-el} interaction is introduced via an on-site Hubbard term. Our DQMC approach allows us to compute real-space Green's functions in a numerically exact manner in the parameter regime where the sign problem remains manageable.


\begin{figure}[t]
    \centering
    \includegraphics[scale=0.5]{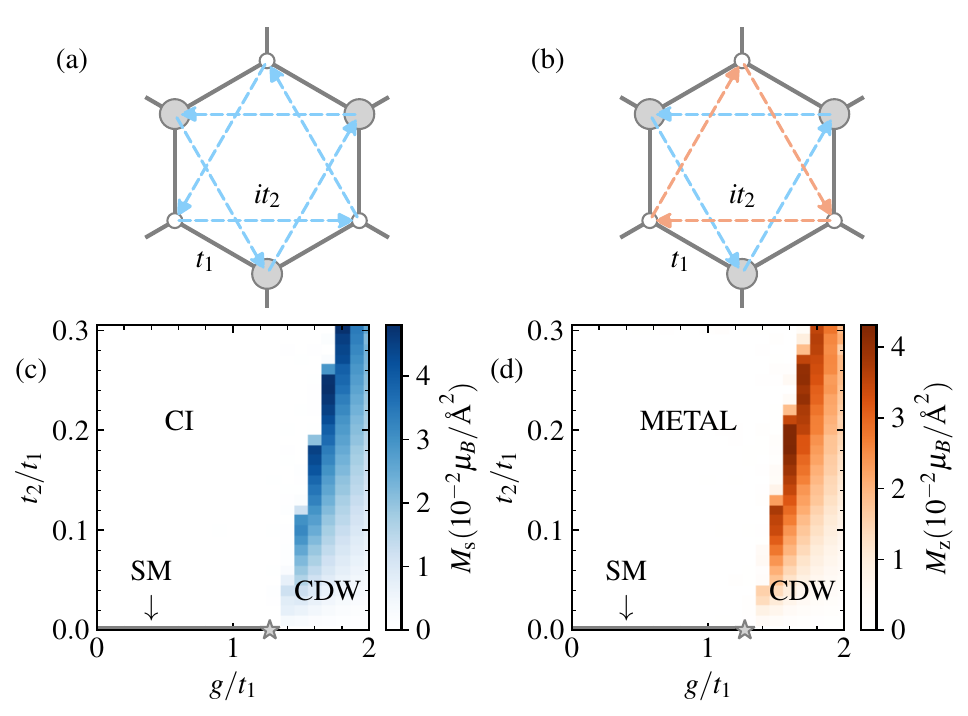}
    \caption{Schematic picture of the standard Haldane (a) and modified Haldane (b) models. Contour plots of the staggered ($M_{\rm{s}} = |M_A - M_B|$) (c) and total ($M_{\rm{z}} = |M_A + M_B|$) (d) orbital magnetization at half-filling. The sublattice-resolved orbital magnetizations are zero inside the semimetal (SM), metal, and Chern insulator (CI) phases, while the charge density wave (CDW) induces finite values of $M_{A/B}$. The gray star marker is from Ref.~\cite{Zhang2019}. All data for $L=6$, $\omega_0=t_1$ and $T/t_1 = 1/12$.
    }
    \label{fig:diagram_g_t2}
\end{figure}

\begin{figure}[h]
    \centering
    \includegraphics[scale = 0.5]{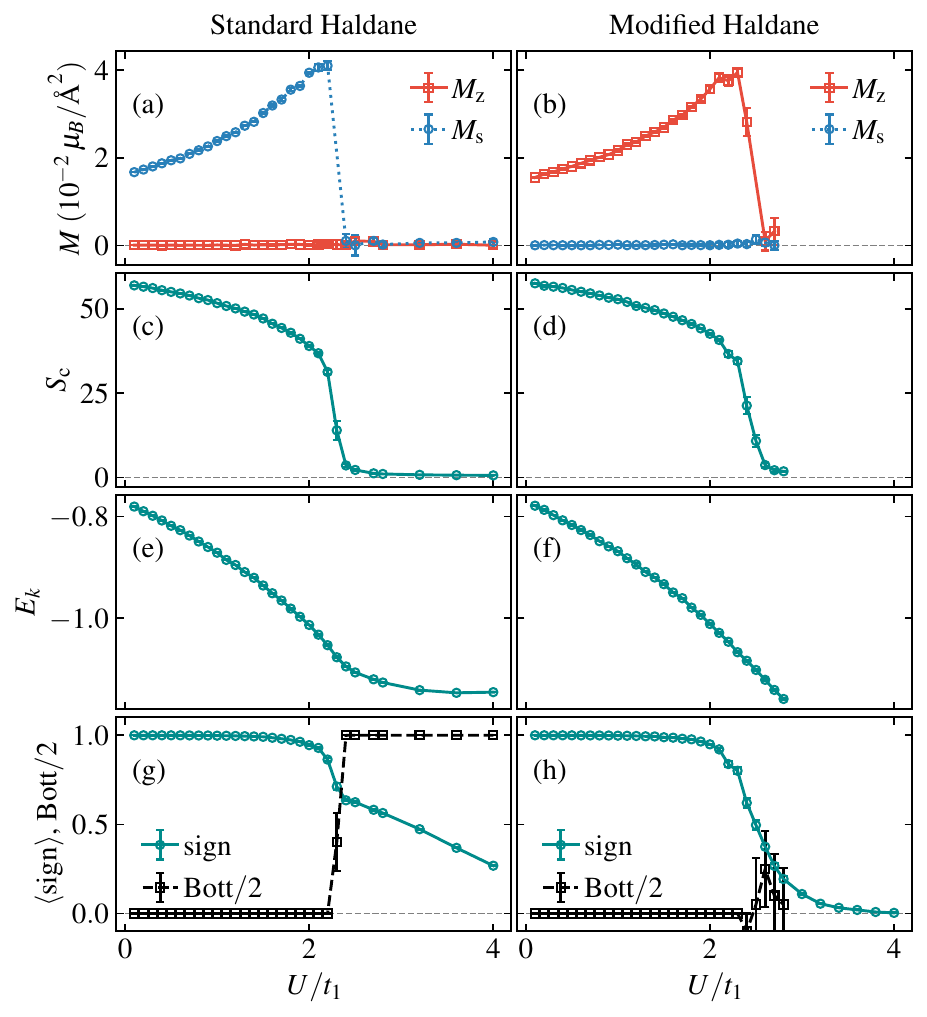}
    \caption{Effect of the Hubbard interaction at $g/t_1=2$. (a),(b) Staggered and total orbital magnetization for the standard and modified Haldane-Holstein models. (c),(d) Charge structure factor. (e),(f) Average electronic kinetic energy. (g),(h) Average sign and many-body Bott index per spin, $B/2$. In (h), $B$ is not quantized once the CDW melts, as expected for a gapless state; observables are shown only up to $U/t_1\approx 2.8$, beyond which the average sign is too small. All data for $L=6$ and $T/t_1=1/12$.
    }
    \label{fig:Hubbard_Mag}
\end{figure}

\prlsection{Model and methods} \label{sec:Method} The Hamiltonian considered in this work reads 
\begin{eqnarray}
\hat{\mathcal{H}}&\!=\!&\!-t_1 \! \sum_{\langle {\bf i}, {\bf j} \rangle, \s}\! \left(\hat c^{\dagger}_{{\bf i}\s}\hat c^{\phantom{\dagger}}_{{\bf j}\s}\!+\!\text{H.c.}\right)\!+\!t_2\! \sum_{\langle \langle {\bf i},{\bf j}\rangle \rangle,\s} \!\left(i \nu^{\alpha}_{{\bf i}{\bf j}} \hat c^{\dagger}_{{\bf i}\s} \hat c^{\phantom{\dagger}}_{{\bf j}\s}\!+\! \text{H.c.}\right) \nonumber \\
& &  + \sum_{\iv} \left[ \frac{\hat{P}_{\iv}^{2}}{2M} + \frac{M \omega_{0}^{2}}{2} \hat{X}^{2}_{\iv} \right]  - g \sum_{\iv} (\hat n^{\vphantom{2}}_{\iv}-1) \hat{X}^{\vphantom{2}}_{\iv}, \label{Htot}
\end{eqnarray}
where $\hat c_{\iv \s}^{\phantom{\dagger}}$ ($\hat c_{\iv \s}^\dagger$) annihilates (creates) an electron of spin $\s=\uparrow, \downarrow$ at site $\iv$, and
$\hat n_{\iv}=\hat n_{\iv\uparrow}+\hat n_{\iv\downarrow}$, with $\hat n_{\iv \s}=\hat c^\dagger_{\iv \s}\hat c^{\phantom{\dagger}}_{\iv \s}$. Here, $t_1$ denotes the nearest-neighbor (NN) hopping amplitude on the honeycomb lattice. The following term describes complex next-nearest-neighbor (NNN) hopping $i\nu_{{\bf i}{\bf j}}^{\alpha}t_2$. We consider two models that differ only in the choice of $\nu_{{\bf i}{\bf j}}^{\alpha}$. The first correspond to the spinful standard Haldane model ($\alpha=$ H), where $\nu_{{\bf i}{\bf j}}^{\rm H}=+1$ ($-1$) for clockwise (counterclockwise) hoppings on sublattice $A$ ($B$) \cite{Haldane1988}. The second is a spinful modified Haldane model \cite{Colomes2018, Zhou2020, Vila2019}, defined by $\nu_{{\bf i}{\bf j}}^{\text{mH}} = +1$ ($+1$) for clockwise (counterclockwise) hoppings in sublattice $A$ ($B$). Both models are schematized in Figs.~\ref{fig:diagram_g_t2}(a) and \ref{fig:diagram_g_t2}(b). The third term describes dispersionless on-site phonons of frequency $\omega_0$ as quantum harmonic oscillators with mass $M$, and the last term is the on-site Holstein {\it el-ph} coupling of strength $g$. Unless stated otherwise, we set $t_1=1 \text{eV}$ and $t_2=0.2 t_1$ and use periodic boundary conditions in our numerical calculations. We work at half filling, where the staggered CDW is commensurate. There, the average sign stays close to one except on approaching the CDW transition~\cite{SM} and at finite $U$ [Figs.~\ref{fig:Hubbard_Mag}(g) and \ref{fig:Hubbard_Mag}(h)].

To quantify the orbital magnetization within our QMC approach, we follow Bianco and Resta \cite{Bianco2013} starting from the primary definition of orbital magnetization: $M=-(ie)/(2\hbar cA)\sum_{\epsilon < \mu}\langle\phi_n\big| \hat {\bf r}\boldsymbol{\times} \big[\hat{\mathcal{H}}, \hat {\bf r}\big]\big|\phi_n\rangle=-(ie)/(2\hbar cA)\sum_{\epsilon < \mu} \big(\langle\phi_n\big|\hat{x}\hat{\mathcal{H}}_0\hat{y}\big|\phi_n\rangle- \langle\phi_n\big|\hat{y}\hat{\mathcal{H}}_0\hat{x}\big|\phi_n\rangle\big)$, where, in the second equality, we used the fact that the Holstein coupling is site-diagonal and therefore commutes with the position operator. $\hat{\mathcal{H}}_0$ is the non-interacting Hamiltonian and contains only the NN ($t_1$) and NNN ($it_2 \nu_{{\bf i}{\bf j}}^{\alpha}$) hopping terms. Nevertheless, here, $|\phi_n\rangle$ represents the many-body states of the full Hamiltonian of Eq.~\eqref{Htot}. Analogously to the construction of Ref.~\cite{Bianco2013}, one can define single-particle density matrices for the occupied subspace, $\hat{\mathcal{P}}$, and its complement $\hat{\mathcal{Q}}=\mathbb{1}-\hat{\mathcal{P}}$~\cite{Melo2023,SousaJr2026}. But now, applying the completeness relation to the free Hamiltonian generates additional terms: $\hat{\mathcal{H}}_0=\hat{\mathcal{P}}\hat{\mathcal{H}}_0\hat{\mathcal{P}}+\hat{\mathcal{Q}}\hat{\mathcal{H}}_0\hat{\mathcal{Q}}+\hat{\mathcal{V}}$, where $\hat{\mathcal{V}}=\hat{\mathcal{Q}}\hat{\mathcal{H}}_0\hat{\mathcal{P}}+\hat{\mathcal{P}}\hat{\mathcal{H}}_0\hat{\mathcal{Q}}$. The extra term $\hat{\mathcal{V}}$, when sandwiched between the $\hat{x}$ and $\hat{y}$ operators, renders the magnetization intractable, as discussed in Ref. \cite{Bianco2013}. Furthermore, the term $\hat{\mathcal{V}}$ should vanish in the non-interacting limit. We may argue that it should be less dominant than the other terms arising from the projective Hamiltonian procedure, particularly in the static-phonon limit, and therefore take $\hat{\mathcal{V}} \rightarrow 0$. With this assumption, and separating the contributions from sublattices $\gamma=A$ and $B$ \cite{Lage2026, Saati2026}, we follow the derivation in Ref. \cite{Bianco2013} to obtain: $M_{\gamma}=\int m({\bf r}_{\gamma}) d{\bf r}_{\gamma}/\mathcal{S}$, where the integral is evaluated over the bulk region of area $\mathcal{S}$, excluding the edges \cite{Bianco2013}, and
\begin{eqnarray}
m({\bf r}_{\gamma})&=&\frac{e}{\hbar c}\text{Im}\langle {\bf r}_{\gamma}\big|\hat{\mathcal{P}}\hat{x}\hat{\mathcal{Q}}\hat{\mathcal{H}}_0\hat{\mathcal{Q}}\hat{y}\hat{\mathcal{P}}-\hat{\mathcal{Q}}\hat{x}\hat{\mathcal{P}}\hat{\mathcal{H}}_0\hat{\mathcal{P}}\hat{y}\hat{\mathcal{Q}} \big|{\bf r}_{\gamma}\rangle \nonumber \\
& &+\mu\frac{e}{\hbar c} \mathcal{C}({\bf r}_{\gamma}). \label{eq:msigma}
\end{eqnarray}
In the above expression $\mathcal{C}({\bf r}_{\gamma})=2\text{Im}\langle {\bf r}_{\gamma}\big|\hat{\mathcal{Q}}\hat{x}\hat{\mathcal{P}}\hat{y}\hat{\mathcal{Q}}\big| {\bf r}_{\gamma}\rangle$. For Eq.~\eqref{Htot}, half-filling occurs at chemical potential $\mu=0$. Following Refs. \cite{Melo2023, SousaJr2026} the density matrices are replaced in terms of the equal-time real-space Green's function, $\hat{\mathcal{P}}\rightarrow \hat G$ and $\hat{\mathcal{Q}}\rightarrow \mathbb{1}-\hat G$, where $G_{{\bf i}{\bf j}, \sigma}=\langle \hat c^{\phantom{\dagger}}_{{\bf i}\sigma} \hat c^{\dagger}_{{\bf j}\sigma}\rangle$ is obtained from a DQMC calculation. Finally, for the model described by Eq.~\eqref{Htot}, one can define the net and staggered orbital magnetizations $M_z=|M_A+M_B|$ and $M_s=|M_A-M_B|$, respectively \cite{Saati2026, Lage2026}. 

The emergence of charge order is quantified via equal-time correlations and their size dependence. In particular, we measure the staggered charge structure factor at $\mathbf{q}=0$,
\begin{equation}
S_{c} \equiv \frac{1}{N}\sum_{\mathbf{r},\mathbf{r}'} 
\left\langle \big(\hat n_{A,\mathbf{r}}-\hat n_{B,\mathbf{r}}\big)\big(\hat n_{A,\mathbf{r}'}-\hat n_{B,\mathbf{r}'}\big)\right\rangle ,
\label{eq:scdw}
\end{equation}
where $A,B$ label the two sublattices, $\mathbf{r}$ denotes unit-cell positions, and $N=2L^2$ is the total number of sites on an $L\times L$ honeycomb lattice. We additionally consider $m_c^2 \equiv S_c/N$, which extrapolates to the squared CDW order parameter as $L\to\infty$ to diagnose long-range staggered CDW order.

The charge-order phase diagrams of the standard and modified Haldane-Holstein models in $L=6$ systems are presented in Figs.~\ref{fig:diagram_g_t2}(c) and \ref{fig:diagram_g_t2}(d). As detailed below, at sufficiently strong {\it el-ph} coupling, long-range CDW order develops in both models at half-filling. This CDW phase coexists with orbital antiferromagnetic order \cite{Saati2026, Lage2026} in the standard model and orbital ferromagnetic order in the modified model.


\begin{figure}[t]
    \centering
    \includegraphics[scale=0.5]{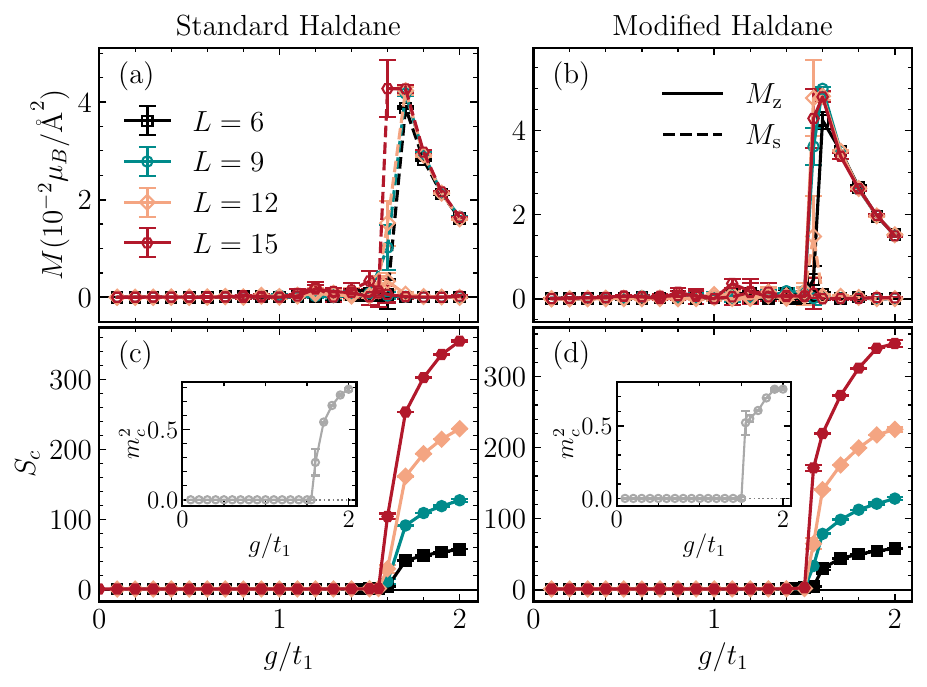}
    \caption{Orbital magnetization as a function of $g/t_1$ for the standard (a) and modified (b) Haldane-Holstein model. The lower panels (c,d) show the corresponding charge structure factors for several lattice sizes. The insets show the charge order parameter extrapolated to the thermodynamic limit. All data for $\omega_0=t_1$, $t_2=0.2 t_1$ and $T/t_1 = 1/2L$.}
    \label{fig:mag_and_scdw_vs_g}
\end{figure}

\prlsection{Interaction-driven orbital magnetization} In Fig.~\ref{fig:mag_and_scdw_vs_g}, we show how the charge correlation function and orbital magnetization vary with the {\it el-ph} coupling strength for $\omega_0=t_1$, $t_2=0.2 t_1$, and different system sizes. For small $g$, $S_c$ remains vanishingly small as the system size $L$ increases in both models. In this regime, the standard Haldane-Holstein model is a gapped Chern insulator (CI), whereas the modified Haldane-Holstein model is metallic \cite{Colomes2018}. For coupling strengths above $g_c \sim 1.6 t_1$ in the standard Haldane-Holstein model and $g_c \sim 1.5 t_1$ in the modified model, the charge-structure factor begins to scale with $N$, indicating the onset of long-range CDW order. The insets in panels (c) and (d) show the finite-size scaling result of the charge order parameter, obtained through a linear extrapolation of the charge structure factor. This slight difference in $g_c$ can be attributed to the noninteracting modified model's metallic behavior, which enhances Fermi-surface instabilities and lowers the critical coupling required for CDW formation. Furthermore, in the standard Haldane-Holstein model, the transition is of first order, consistent with the results of Ref. \cite{SousaJr2026}. In the Supplementary Material \cite{SM}, we provide additional data on the onset of CDW order in the modified Haldane-Holstein model, which also exhibits signatures of a first-order transition. 

The formation of a CDW spontaneously breaks the sublattice symmetry of the Hamiltonian in Eq.~\eqref{Htot}. As shown in Fig.~\ref{fig:mag_and_scdw_vs_g}(a) and \ref{fig:mag_and_scdw_vs_g}(b), this causes both models to develop {\it el-ph}-driven orbital magnetism. While the standard Haldane-Holstein model develops a finite staggered orbital magnetization ($M_{\mathrm{s}}\neq 0$) but vanishing net magnetization ($M_{\mathrm{z}}=0$), characteristic of an orbital antiferromagnet, the modified model exhibits finite net magnetization ($M_{\mathrm{z}}\neq 0$) but a vanishing staggered component ($M_{\mathrm{s}}=0$), characteristic of an orbital ferromagnet. In each model, the corresponding finite component rises abruptly just beyond the CDW transition. It then gradually decreases as the {\it el-ph} coupling is further strengthened. Interestingly, the mean–field calculations reported in the End Matter capture this general trend, although they significantly overestimate the quantitative values. Indeed, this mean-field approach is representative only in the zero-phonon-frequency limit.

\begin{figure}[t]
    \centering
    \includegraphics[scale = 0.5]{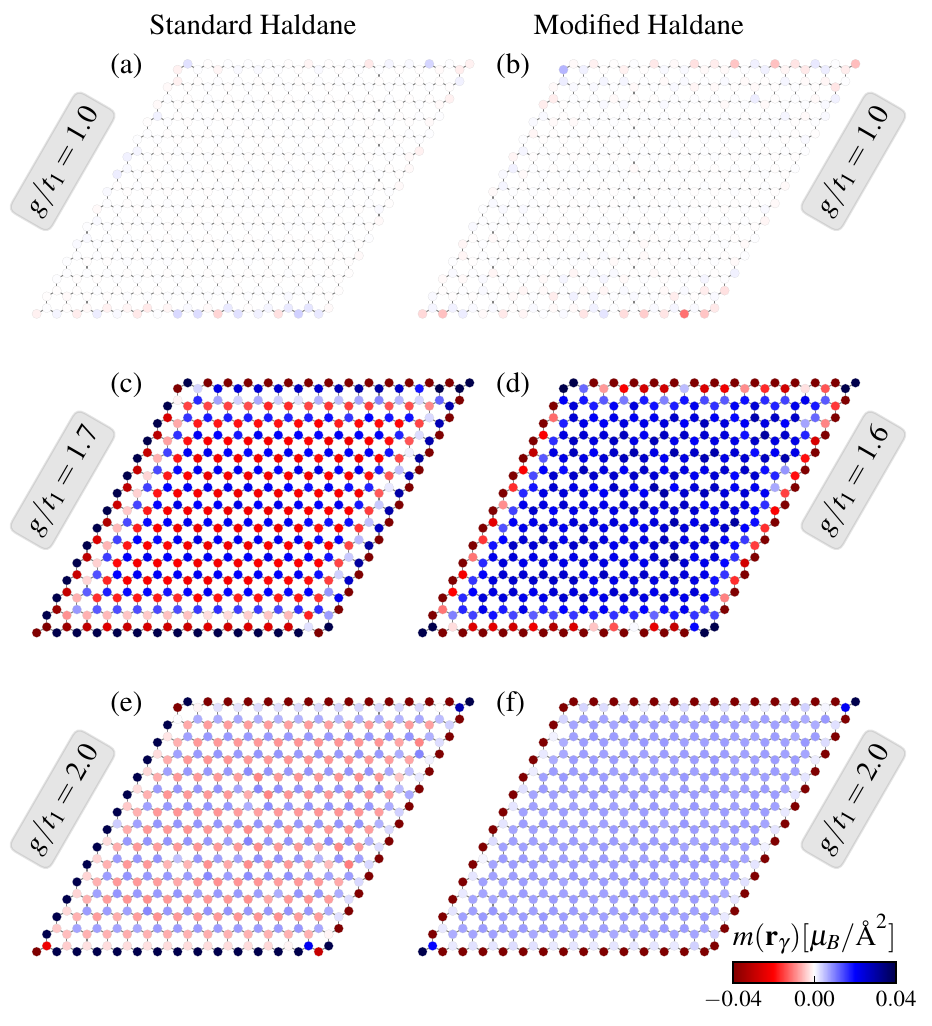}
    \caption{Site-resolved $m({\bf r}_{\gamma})$ from Eq. (\ref{eq:msigma}) across the CDW phase transition for the standard (a,c,e) and modified (b,d,f) Haldane models for $t_2/t_1 = 0.2$, $\omega_0/t_1=1.0$, $L=15$, $T/t_1 = 1/30$.
    }
    \label{fig:real_space_M}
\end{figure}

\prlsection{Real-space profile}
In Fig. \ref{fig:real_space_M}, we present site-resolved orbital magnetization markers \cite{Bianco2013} across the CDW phase transition for both models. For {\it el-ph} coupling strengths below $g_c$ [Fig. \ref{fig:real_space_M}(a,b)], $m({\bf r}_{\gamma})$ is vanishingly small at every site in the bulk. As the {\it el-ph} coupling increases, driving the system toward the CDW phase, the standard Haldane-Holstein model [Fig. \ref{fig:real_space_M}(e)] develops a spatial pattern of $m({\bf r}_{\gamma})$ that yields a finite $M_s$ and vanishing $M_z$. In contrast, the pattern of $m({\bf r}_{\gamma})$ in Fig. \ref{fig:real_space_M}(f) for the modified Haldane-Holstein model yields a finite $M_z$ and vanishing $M_s$.

It is worth noting that, although the results in Fig. \ref{fig:real_space_M} illustrate the behavior observed in Figs. \ref{fig:mag_and_scdw_vs_g}(a,b), $m({\bf r}_{\gamma})$ itself is neither gauge-invariant nor origin-independent and cannot be formally interpreted as a microscopic magnetic moment \cite{Selenznev2023}. Only its spatial average over a region is physically meaningful.

\prlsection{Effect of electron-electron interaction} We now study the interplay between {\it el-ph} and {\it el-el} interactions by including in the Hamiltonian of Eq. (\ref{Htot}) an on-site Hubbard term:
\begin{eqnarray}
\mathcal{\hat H}_U=U\sum_{\iv}\left(\hat n_{\iv\uparrow}-\frac{1}{2}\right)\left(\hat n_{\iv\downarrow}-\frac{1}{2}\right).
\label{Hu}
\end{eqnarray}
As discussed below, including this term rapidly worsens the sign problem in the Chern-insulating and metallic phases of the Haldane-Holstein models because the effective interaction becomes repulsive, rendering DQMC calculations with finite Hubbard coupling infeasible for small $g$. Nevertheless, in the CDW phase, the sign problem remains mild even for relatively large values of $U$.

In Fig.~\ref{fig:Hubbard_Mag}, we show how including the Hubbard interaction affects orbital magnetism, charge ordering, and the topological properties of Haldane-Holstein models in the CDW phase. For the standard Haldane-Holstein model, the $M_s$ component initially increases with $U$, reaches a maximum, and then drops to zero at larger Hubbard coupling strengths [Fig.~\ref{fig:Hubbard_Mag}(a)]. The same trend is observed for $M_z$ in the modified Haldane-Holstein model, as shown in Fig.~\ref{fig:Hubbard_Mag}(b). Note that $M_s$ in the modified Haldane-Holstein model and $M_z$ in the standard model remain zero, irrespective of the value of $U$.

The behavior of the orbital magnetization components can be understood by analyzing how $U$ affects the kinetic energy $E_k$ and charge structure factors $S_c$. The orbital magnetism in both models arises from the interplay between oriented complex hopping, which gives rise to finite magnetic moments, and the sublattice density imbalance induced by the CDW order, which breaks the cancellation between the two contributions at half-filling. Including $U$ in the CDW phase enhances the average hopping in both models, as indicated by the decrease in the calculated kinetic energy in Fig. \ref{fig:Hubbard_Mag} (e, f). Nevertheless, further increasing $U$ destroys CDW order, as evidenced by the vanishing of $S_c$ in Fig. \ref{fig:Hubbard_Mag} (c,d), thereby restoring sublattice density balance and suppressing orbital magnetism at half-filling in both models.

After the CDW order is destroyed, the Hubbard interaction drives the standard Haldane-Holstein model back into the Chern insulator phase, as indicated by the many-body Bott index ($B=2$) \cite{SousaJr2026} shown in Fig. \ref{fig:Hubbard_Mag}(g). The modified Haldane-Holstein model, in turn, becomes metallic again when the CDW disappears. In both cases, the Hubbard interaction rapidly decreases the average determinant sign outside the CDW phase [Fig. \ref{fig:Hubbard_Mag} (g,h)], preventing finite-size scaling analysis. However, based on the results for the CDW transition at $U=0$, the critical points are expected to lie close to those obtained for $L=6$ and $T/t_1=1/12$. Even in the standard Haldane--Holstein model, where the sign decays more slowly [$\langle{\rm {sign}}\rangle\approx 0.3$ at $U/t_1=4$ for $L=6$], the regime $U/t_1>4$ is inaccessible to DQMC. One can define an effective local interaction, $U_{\rm {eff}}/t_1 = U/t_1 - g^2/\omega_0^2$ \cite{Costa2021}, which, when repulsive, favors spin antiferromagnetic correlations that rapidly worsen the sign problem. Therefore, applying DQMC to study orbital magnetism requires restricting ourselves to the regime where the effective interaction $U_{\rm {eff}}$ is dominated by the {\it el-ph} coupling and remains attractive.

We also note that Hartree-Fock and dynamical mean-field theory studies of {\it el-el} interaction effects on orbital magnetization have been performed \cite{Nourafkan2014, Sjostrand2019, Liu2026}. However, their biased nature warrants caution, as they do not provide reliable exact real-space Green's functions. 


\prlsection{Summary and outlook}
\label{sec:Conclusions}
 Using DQMC calculations, we show that {\it el–ph} coupling spontaneously breaks sublattice symmetry in the half-filled Haldane–Holstein models, favoring long-range CDW order and giving rise to orbital ferromagnetic and antiferromagnetic phases. We also analyze how the Hubbard interaction restores this symmetry and suppresses orbital magnetism. 
 
 Our methodology opens the possibility of investigating orbitronic properties at a rigorous many-body level while properly accounting for fluctuations. Understanding the interplay between orbitronic properties and other correlated phases, such as superconductivity, pair-density-wave, and spin-density-wave states, represents a fascinating direction for future work based on QMC methods.

 Finally, we note that the models used here to introduce our many-body approach have realistic physical applications. The standard Haldane model can describe the topological properties of certain twisted graphene systems \cite{Wang2026}, while the modified Haldane model is relevant to van der Waals heterostructures \cite{Frank2018} and ferrovalley materials \cite{Tong2016}.

\prlsection{Acknowledgments}\label{sec:acknowledgements} The authors are grateful to the Brazilian Agencies Conselho Nacional de Desenvolvimento Científico e Tecnológico (CNPq), Coordenação de Aperfeiçoamento de Pessoal de Ensino Superior (CAPES), and Fundação de Amparo à Pesquisa do Estado do Rio de Janeiro (FAPERJ). S.d.A.S.-J thanks FAPERJ, Grant No. SEI-260003/010064/2026. TPC acknowledges CNPq (Grant No. 305647/2024-5). R.M.~acknowledges that the research was funded in part by the Robert A.~Welch Foundation, Grant \#L-E-0001-19921203. T.P.~acknowledges support from FAPERJ Grants No.~E-26/210.100/2023, E-26/210.781/2025 and  E-26/200.230/2026, and CNPq grant Nos.~308335/2019-8 and 442072/2023-6. TGR acknowledges support from the EIC Pathfinder OPEN grant 101129641 “OBELIX”, CNPq Grant No 305013/2024-6, FAPERJ (Grant No E-26/200.511/2026) and National Institute of Science and Technology on Nanocarbon and 2D Materials. 


\prlsection{Data availability}The data that support the findings of this article are openly available~\cite{open_data}. 

\color{black}

\bibliography{references}
\newpage
\begin{center}
\textbf{End Matter}
\end{center}

\begin{figure}[h]
    \centering
    \includegraphics[scale = 0.5]{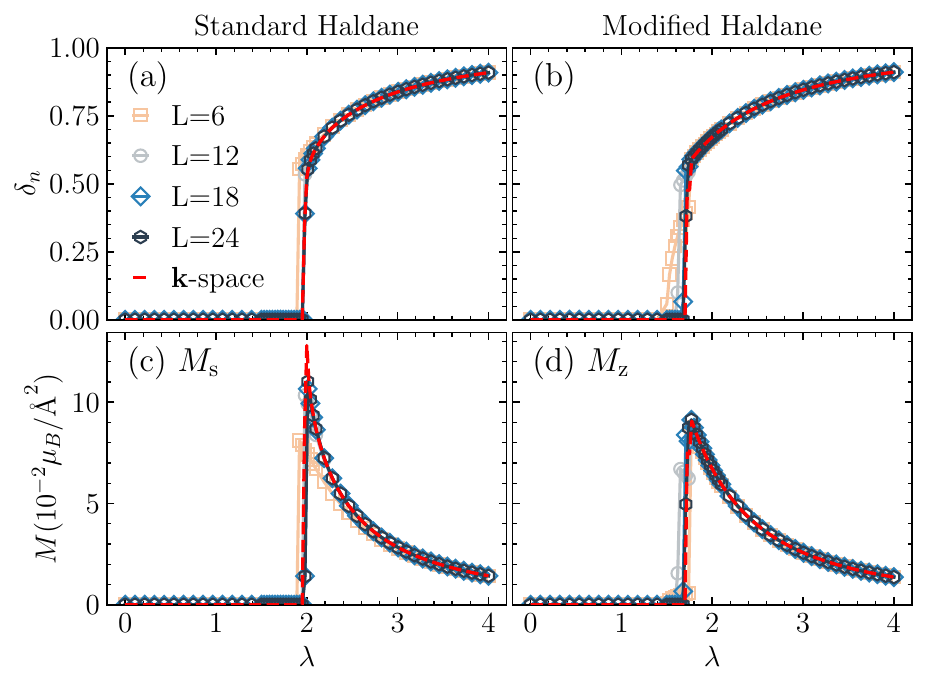}
    \caption{Mean-field results for $t_2 = 0.2 t_1$. The CDW order parameter for (a) the standard Haldane model and (b) the modified model. Markers represent real-space mean-field results for several lattice sizes, while the red dashed line shows the $\mathbf{k}$-space solution, representative of the thermodynamic limit. The bottom panels show the staggered (c) and total (d) orbital magnetization for the standard and modified models, respectively.
    }
    \label{fig:mft_results}
\end{figure}

\prlsection{Mean Field theory for the modified Haldane-Holstein model} Here, we treat the {\it el-ph} Holstein coupling at the mean-field level. We consider the adiabatic limit $\omega_0 \to 0$ while keeping the elastic constant $M\omega_0^2$ finite. At zero phonon frequency, the mean-field solution becomes exact, so we now express the results in terms of the effective coupling $\lambda = g^2/\omega_0^2$.  Based on the DQMC results, which support a staggered charge order, we then replace the phonon operator by its expectation value using the ansatz $\hat{X}_\iv \;\rightarrow\; X_0 +\xi_\iv \delta X $. The effective mean-field Hamiltonian becomes: 
\begin{eqnarray}
 \mathcal{H}_{\text{mf}} &\!=\!&\!-t_1 \! \sum_{\langle {\bf i}, {\bf j} \rangle, \s}\! \left(\hat c^{\dagger}_{{\bf i}\s}\hat c_{{\bf j}\s}+\text{H.c.}\right) \nonumber \\
 &&+t_2\! \sum_{\langle \langle {\bf i},{\bf j}\rangle \rangle,\s} \!\left(i \nu^{\alpha}_{{\bf i}{\bf j}} \hat c^{\dagger}_{{\bf i}\s} \hat c_{{\bf j}\s} + \text{H.c.}\right) \nonumber \\
 &&+ \sum_{\iv} \frac{M\omega_0^2}{2}\, \delta X ^2
- g\,\delta X\sum_{\iv} \xi_{\iv} n_{\iv}.
\label{eq:MFT_hamiltonian-r}
\end{eqnarray}
where $\xi_{\iv}=+1(-1)$ for site $\iv$ in sub-lattice A(B). In the thermodynamic limit, this Hamiltonian can be written in ${\bf k}$-space:
\begin{eqnarray}
 \mathcal{H}_{\text{mf}}({\bf k}) &\!=\!& \sum_{{\bf k}}\boldsymbol{d}({\bf k})\cdot \hat{\boldsymbol{\tau}}
\label{eq:MFT_hamiltonian-k}
\end{eqnarray}
where, $\hat{\boldsymbol{\tau}}=(\tau_0,\tau_x,\tau_y,\tau_z)$ are Pauli matrices associated to sublattice. For the modified Haldane model, we also introduce $d_0({\bf k})=
4t_2\sin(\kappa_x)
\left[
\cos(\kappa_x)-\cos(\kappa_y)
\right]$, $d_x({\bf k})=-t_1\left[
1+2\cos(\kappa_x)\cos(\kappa_y)
\right]$, $d_y({\bf k})=-2t_1\cos(\kappa_x)\sin(\kappa_y)$ and, $d_z({\bf k})=-g\delta X$, with $\kappa_x=k_x/2$ and $\kappa_y=\sqrt{3}k_y/2$. In the standard Haldane model, the functions $d_x({\bf k})$ and $d_y({\bf k})$ remain unchanged, while $d_0({\bf k})=0$ and $d_z({\bf k}) = -g\delta X+ 4t_2\sin(\kappa_x) \left[ \cos(\kappa_x)-\cos(\kappa_y) \right]$. The Hamiltonians in Eqs. (\ref{eq:MFT_hamiltonian-r}, \ref{eq:MFT_hamiltonian-k}) can be treated within the single-particle picture, with the CDW mean-field parameters $\delta X$ determined self-consistently. When $\delta X$ is finite, the two sublattices are charge-imbalanced.

In Fig. \ref{fig:mft_results} (a, b), we show the sublattice charge imbalance as a function of $\lambda$ for $t_2=0.2 t_1$, calculated in real space for several lattice sizes $L$ and in $\mathbf{k}$-space using a $100 \times 100$ momentum grid. The transition to the CDW phase driven by {\it el-ph} coupling also exhibits signatures of first-order behavior at the mean-field level.

\prlsection{Orbital magnetism at Mean-Field level} With the converged order parameter $\delta X$ in hand, we then compute the total and staggered orbital magnetization. For the real-space calculations based on the Hamiltonian in Eq. (\ref{eq:MFT_hamiltonian-r}), we employ the method described in Eq. (\ref{eq:msigma}). Again, because the Holstein {\it el-ph} coupling is site-diagonal, it commutes with the position operator, so only the free term of the Hamiltonian appears in the expression for magnetization. The effects of {\it el-ph} coupling enter through the mean-field ground-state projector.

For a system in the thermodynamic limit, one can use the ${\bf k}$-space formula from the \emph{modern theory} to calculate the total orbital magnetization. This formula was recently generalized to mean-field theories \cite{Zhu2026, Liu2026, Kang2026}: 
\begin{equation}
M_{\text{z}} = \int_{\rm BZ}\frac{d^2k}{(2\pi)^2}
\sum_n f_{n\mathbf{k}}
\left[m_{n\mathbf{k}}+ \dfrac{e}{\hbar c} \left(\mu-\varepsilon_{n\mathbf{k}}\right) \Omega_{n\mathbf{k}} \right],
\end{equation}
where $|u_{n\mathbf{k}}\rangle$ and $\varepsilon_{n\mathbf{k}}$ are the
mean-field Bloch eigenstates and eigenvalues of Eq. (\ref{eq:MFT_hamiltonian-k}), respectively, $f_{n\mathbf{k}}$ is the Fermi-Dirac distribution, and $\mu$ is the chemical potential [for half-filling in Haldane-Holstein models, $\mu\rightarrow0$]. The sum over $n$ includes the Bloch bands and spin index. The integral over the Brillouin zone involves the orbital magnetic moment of Bloch states and the Berry curvature, defined as follows:
\begin{equation}
m_{n\mathbf{k}}=-\frac{ie}{2\hbar c}\left\langle
\mathbf{\nabla}_{\mathbf{k}}u_{n\mathbf{k}}\left|\times \left[\mathcal{H}_{\text{mf}}({\bf k})-\varepsilon_{n\mathbf{k}}\mathbb{1}\right] \right|\mathbf{\nabla}_{\mathbf{k}}u_{n\mathbf{k}} \right\rangle,
\end{equation}
and
\begin{equation}
\Omega_{n\mathbf{k}}
=
i\left\langle
\mathbf{\nabla}_{\mathbf{k}}u_{n\mathbf{k}}
\left|
\mathbf{\times}
\right|
\mathbf{\nabla}_{\mathbf{k}}u_{n\mathbf{k}}
\right\rangle, 
\end{equation}
where $\mathbf{\nabla}_{\mathbf{k}}=\partial_{k_x}\vec{x}+\partial_{k_y}\vec{y}$ and $\mathbf{\times}$ is the cross product.

To calculate the staggered magnetization in the thermodynamic limit, we follow a sub-lattice projection procedure analogous to that employed in Refs. \cite{Lage2026, Saati2026}. For $\mu=0$, one obtain:
\begin{equation}
M_{\text{s}}
=
\left|\int_{\rm BZ}\frac{d^2k}{(2\pi)^2}
\sum_n f_{n\mathbf{k}}
m_{n\mathbf{k}} p_{n\mathbf{k}}\right|
,
\end{equation}
where
\begin{equation}
p_{n\mathbf{k}}
=
P_{n\mathbf{k}}^A-P_{n\mathbf{k}}^B = |\braket{A}{u_{n\textbf{k}}}|^2 - |\braket{B}{u_{n\textbf{k}}}|^2.
\end{equation}

In Fig. \ref{fig:mft_results} (c,d), we show the orbital magnetization components as a function of {\it el-ph} coupling across the CDW transition in both Haldane-Holstein models. The results are consistent with the ones obtained from DQMC shown in Fig. \ref{fig:mag_and_scdw_vs_g} of the main text. The main difference is that DQMC yields significantly smaller total and staggered magnetization values than mean-field calculations. 

\begin{figure}
    \centering
    \includegraphics[scale= 0.5]{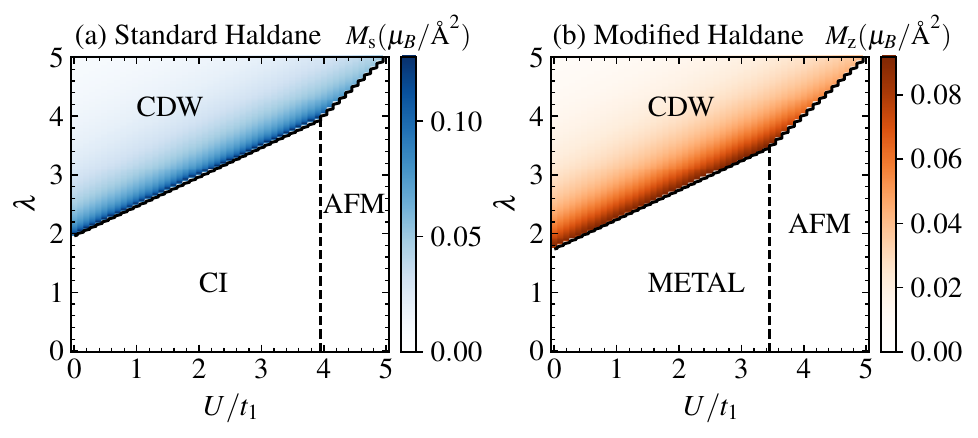}
    \caption {Mean-field phase diagrams for the Standard (a) and Modified (b) Halndane-Hubbard-Holstein models. In each panel, the color intensity inside the CDW phase represents the corresponding finite orbital magnetization component. All data for $t_2=0.2 t_1$.}
    \label{fig:hubb_holstein_mft_diagram}
\end{figure}

\prlsection{Hubbard term}
For the sake of completeness, we also present mean-field calculations of the Haldane-Holstein models including the Hubbard interaction. Using a static Hartree-Fock approach, we then construct the phase diagrams presented in Fig.~\ref{fig:hubb_holstein_mft_diagram}. As in the QMC results, including the Hubbard $U$ in the CDW phase initially enhances the finite components of orbital magnetization [see color scale in Fig. \ref{fig:hubb_holstein_mft_diagram}]. At sufficiently strong $U$, orbital magnetism vanishes after a phase transition destroys CDW order. In both models, the antiferromagnetic (AFM) mean-field solution is independent of the Holstein coupling, which couples to the total density and is insensitive to spin magnetization. Therefore, the CI-AFM and METAL-AFM transition lines do not shift with $\lambda$ in either mean-field phase diagram.

In the mean-field phase diagrams of Fig. \ref{fig:hubb_holstein_mft_diagram}, the AFM-CDW transition follows the line $U/t_1=\lambda$, as expected in the strong-coupling regime \cite{Costa2021}. Near this transition, we observe no intermediate phase, unlike in the case with an additional static staggered sublattice potential $\delta$ \cite{He2024}. We emphasize that although mean-field calculations may qualitatively capture interaction effects, they are biased by the choice of order parameter. Only the QMC approach presented in the main text provides numerically exact phase diagrams for the Haldane-Holstein models. Nevertheless, further mean-field-based analysis can be found in Ref. \cite{SM}.

Finally, the fermion sign problem in DQMC limits access to the regime of strong Hubbard repulsion, necessitating an alternative approach to constructing the $U \times \lambda$ phase diagram at the many-body level. Nevertheless, the numerical results presented in the main text, together with the mean-field analysis, suggest that this regime does not exhibit orbital magnetism.

\prlsection{Exact diagonalization} In the opposite, antiadiabatic limit $\omega_0\to\infty$, the Haldane-Holstein model reduces to the Haldane-Hubbard model with $U=-\lambda$, which we solve by exact diagonalization on 18- and 24-site clusters \cite{SM}. In both models, the ground state changes symmetry sector at a level crossing near $\lambda_c\approx 7t_1$, where $S_c$ jumps and a correlator between sublattice imbalance and NNN loop currents becomes large. Beyond the crossing, this correlator decreases while $S_c$ keeps growing, as $M_s$ and $M_z$ do in Fig.~\ref{fig:mag_and_scdw_vs_g}(a,b).

\beginsupplement

\clearpage

\setcounter{equation}{0}
\setcounter{enumiv}{0} 

\onecolumngrid
\begin{center}
\phantomsection
\label{sec:sm}
{\large\textbf{SUPPLEMENTAL MATERIAL}} \\
\textbf{Electron-Phonon-Driven Orbital Magnetism on Haldane Models}\\
\end{center}
\onecolumngrid

This Supplemental Material provides additional details and results supporting the main text. We describe the determinant quantum Monte Carlo (DQMC) simulations and present the charge-density-wave correlation ratio, histograms of the charge structure factor together with the average sign, the dependence of the orbital magnetization on the phonon frequency, including a comparison with the adiabatic ($\omega_0\to 0$) mean-field limit, exact-diagonalization results in the antiadiabatic limit, and the orbital magnetization of the noninteracting Haldane models with a static sublattice potential. 

\section{QUANTUM MONTE CARLO SIMULATIONS}

In the DQMC approach, the partition function is evaluated using a Suzuki-Trotter decomposition to factorize the imaginary-time evolution operator associated with the non-commuting terms of the Hamiltonian. The inverse temperature is discretized into $L_\tau$ imaginary-time slices, such that $\beta=L_\tau\Delta\tau$. For the Haldane-Hubbard-Holstein Hamiltonian, this yields the approximate factorization
\begin{align}
\nonumber
\mathcal{Z} =\mathrm{Tr}\,e^{-\beta\widehat{\mathcal{H}}} & \approx
\mathrm{Tr}\,
[\cdots e^{-\Delta\tau\widehat{\mathcal{H}}_{K}} e^{-\Delta\tau\widehat{\mathcal{H}}_{ph}} e^{-\Delta\tau\widehat{\mathcal{H}}_{\rm
el-ph}} e^{-\Delta\tau\widehat{\mathcal{H}}_{\rm
U}} \cdots],
\end{align}
with error of $\mathcal{O}(\Delta\tau^2)$, which is usually smaller than the statistical errors, where we have fixed the Trotter discretization $\Delta\tau = 0.1$. Here, $\mathcal{H}_{K}$, $\mathcal{H}_{\rm ph}$, $\mathcal{H}_{\rm el-ph}$, and $\mathcal{H}_{U}$ denote the kinetic, bare phonon, Holstein, and Hubbard Hamiltonian terms, respectively. We then employ a Hubbard-Stratonovich transformation to obtain the  $e^{-\Delta\tau\widehat{\mathcal{H}}_{\rm U}}$ operators as quadratic forms by adding new degrees of freedom, called the Hubbard-Stratonovich fields~\cite{Hirsch1983}. The bosonic and fermionic traces `Tr' lead to
\begin{align}\label{eq:partition_func_Hols}
{\cal Z}  \propto \int \mathcal{D}\{x_{{\bf i},l}\}& \mathcal{D}\{s_{{\bf i},l}\}  \,e^{-\Delta \tau S_{B}} \times 
 \Pi_{\sigma} \bigg[ \mathrm{det}\big(I + B^{\sigma}_{L_\tau} B^{\sigma}_{L_\tau-1} \cdots B^{\sigma}_{1} \big) \bigg],
\end{align}
with $x_{{\bf i},l}$ being phonon degrees of freedom, and $S_{B}$ the bare phonon action,
\begin{align}\label{eq:phonon_action}
S_{B} = \frac{\omega_{0}^2}{2} \sum_{{\bf i}}
 \sum_{l=1}^{M} \bigg[ 
\frac{1}{\omega_{0}^2 \Delta\tau^2} \big( x_{{\bf i},l} - x_{{\bf i},l+1} \big)^2 
+  x^{2}_{{\bf i},l}  \bigg].
\end{align}
The matrices $B^{\sigma}_{l} \equiv B^{\sigma}_{l}(x_{{\bf i},l},s_{{\bf i},l})$ result from a product of an exponential of the kinetic term and site-diagonal matrices with the exponential of the electron-phonon and Hubbard terms, at a given imaginary time slice $l$.
The bosonic traces $\int \mathcal{D}\{x_{{\bf i},l}\} \mathcal{D}\{s_{{\bf i},l}\}$ are performed by Monte Carlo methods. Within this approach, one obtains both equal-time and unequal-time Green's functions, $G^{\sigma}(\tau,\tau^\prime)$, gaining access to higher-order correlation functions. Additional methodological details may be found, e.g., in Refs.\,\cite{Santos2003, Assaad2008,Gubernatis16}.

Within the QMC framework, simulations of charge- or bond-ordered phases can suffer from ergodicity issues. In electron--phonon models, these difficulties can be particularly severe because the phonon fields may evolve very slowly under local Monte Carlo updates, resulting in long autocorrelation times. Such problems can sometimes be alleviated by employing Langevin dynamics~\cite{Batrouni2019}, which can improve sampling efficiency and reduce equilibration times. Here, we employ global update attempts for the phonon fields to accelerate equilibration. In this strategy, all phonon fields along the imaginary-time direction are updated simultaneously for a given spatial site. After each Monte Carlo sweep, during which we attempt to update all $2\times L\times L\times L_\tau$ phonon fields, we additionally attempt $N_{\rm {GM}}\sim L\times L/4$ global moves. With this approach, we typically observe equilibration after $3000$--$5000$ thermalization steps. However, these global updates increase the computational cost because they require recomputing the fermionic Green's function from scratch, which is computationally expensive.

\section{CORRELATION RATIO}

\begin{figure}[h]
    \centering
    \includegraphics[scale = 0.5]{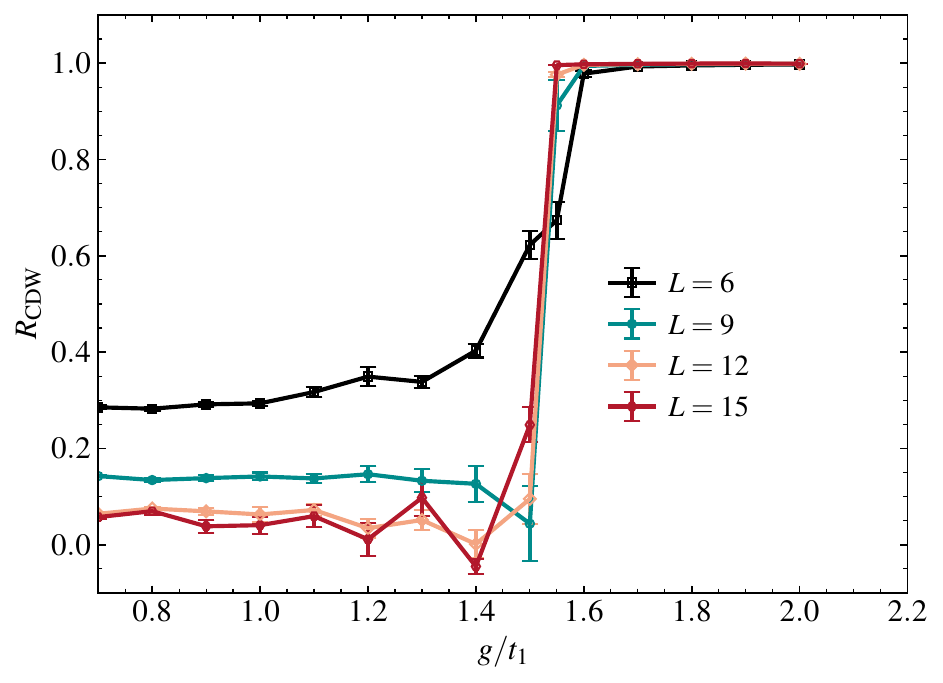}
    \caption{The charge-density-wave (CDW) correlation ratio $R_{\rm CDW}$ as a function of electron-photon coupling $g/t1$ for different lattice sizes. All data for $t_2/t_1 = 0.2$, $\omega_0/t_1 = 1.0$ and temperature $T/t_1 = 1/2L$ in the modified Haldane model.}
    \label{fig:rcdw_supp}
\end{figure}

For $t_2 = 0$ both Haldane models reduce back to the Honeycomb-Holstein model. In such a limit, the phase transition is characterized by the two-dimensional Ising universality class, and therefore is a continuous transition \cite{Zhang2019}. For finite $t_2$, the standard Haldane–Holstein model exhibits signatures of an abrupt, first-order transition, as shown in Ref. \cite{SousaJr2026}. Here, we also found some of these signatures, as shown in Fig.~\ref{fig:rcdw_supp}, which presents the results for the charge correlation ratio,
\begin{equation}
    R_{\rm {CDW}}=1-\frac{S_{c}(\mathbf{q}+\delta\mathbf{q})}{S_{c}(\mathbf{q})},
    \tag{S1}
\end{equation}
where $\mathbf{q}=(0,0)$ is the ordering wave vector of the staggered CDW on the honeycomb lattice and $\delta\mathbf{q}$ is one of the two inequivalent nearest-neighbor momenta to $\mathbf{q}$. Similarly to what was found in the standard Haldane-Holstein model \cite{SousaJr2026}, the modified model also produces an abrupt evolution of the correlation ratio across the CDW transition.

\section{THE SIGN PROBLEM AND THE CHARGE STRUCTURE FACTOR HISTOGRAMS}

\begin{figure}[h]
    \centering
    \includegraphics[scale= 0.5]{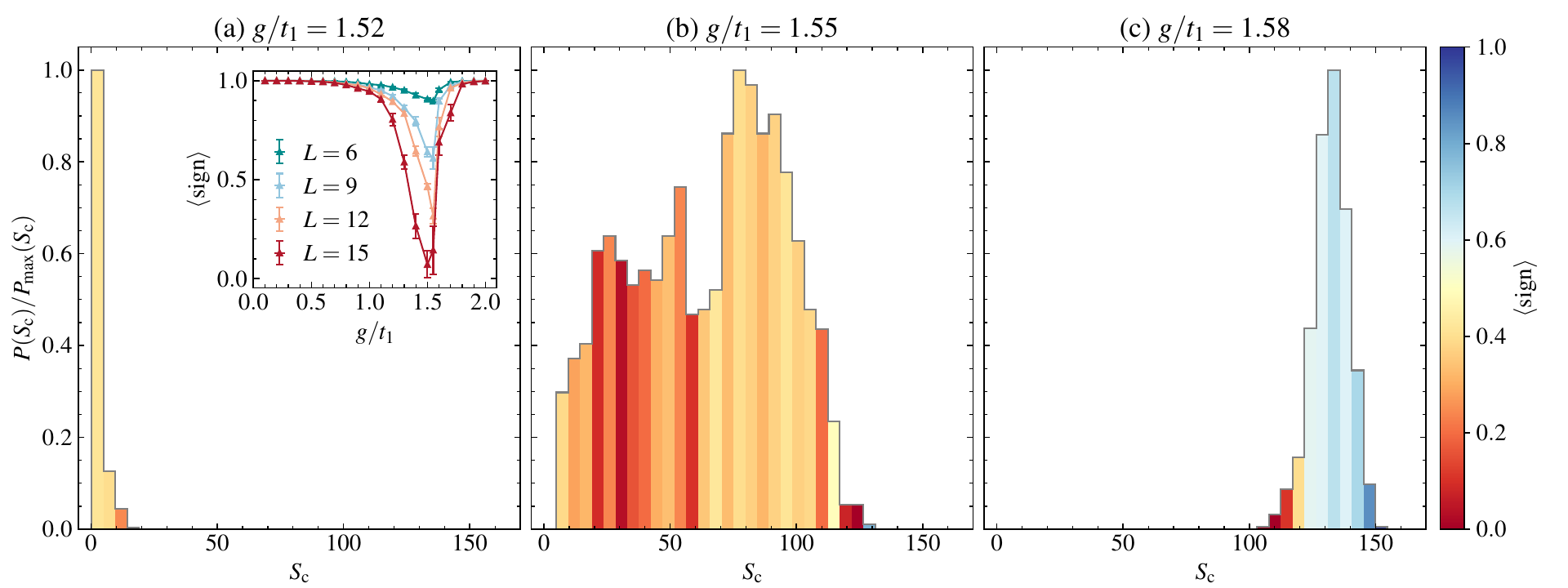}
    \caption{Histogram of the charge structure factor $S_c$ across the METAL-CDW transition in the modified Haldane-Holstein model with $L=12$, $\omega_0=t_1$, $T/t_1=1/24$, $t_2=0.2t_1$. Panels (a), (b), and (c) correspond to $g/t_1=1.52$, $1.55$, and $1.58$, respectively. The color of each histogram bar encodes the average sign for that reweighted bin. The inset in panel (a) shows the average determinant sign as a function of $g/t_1$ for different lattice sizes as $T/t_1 =1/2L$.}
    \label{fig:histograms}
\end{figure}

As in the standard Haldane-Holstein model, the CDW transition in the modified Haldane-Holstein model also exhibits first-order signatures, as bimodal histograms of the order parameter close to the transition point \cite{SousaJr2026}. Figure~\ref{fig:histograms} shows the results for the charge order structure factor for $g\sim g_c$. For $g/t_1=1.52$ (a), the $S_c$ assumes very small values since the system still stands inside the metallic phase, while the peak moves to much larger values for $g/t_1 = 1.58$ (c), inside the CDW phase. Very close to the transition point, $g/t_1 = 1.55$ (b), the histogram broadens, acquiring multiple peaks. Such a distribution is consistent with the coexistence of competing phases, a characteristic signature of a first-order transition. By contrast, a continuous transition is generally associated with critical fluctuations and finite-size scaling, rather than a pronounced bimodal distribution indicative of phase coexistence. Although histogram shapes alone do not establish the order of a transition conclusively, the observed distributions provide evidence consistent with first-order behavior. The Haldane hopping breaks time-reversal symmetry, and therefore the modified Haldane-Holstein model is not free from the fermion sign problem in our DQMC approach \cite{White1988,Mondaini2022,Mondaini2023}. As the system undergoes a phase transition, the average sign distribution within each histogram changes, where the overall tendency is that the average determinant sign decreases close to the critical point \cite{Mondaini2022}. This trend is shown in the inset of panel~\ref{fig:histograms}\,(a).

\section{EFFECTS OF PHONON FREQUENCY ON THE ORBITAL MAGNETIZATION}

\begin{figure}[h]
    \centering
    \includegraphics[scale = 0.5]{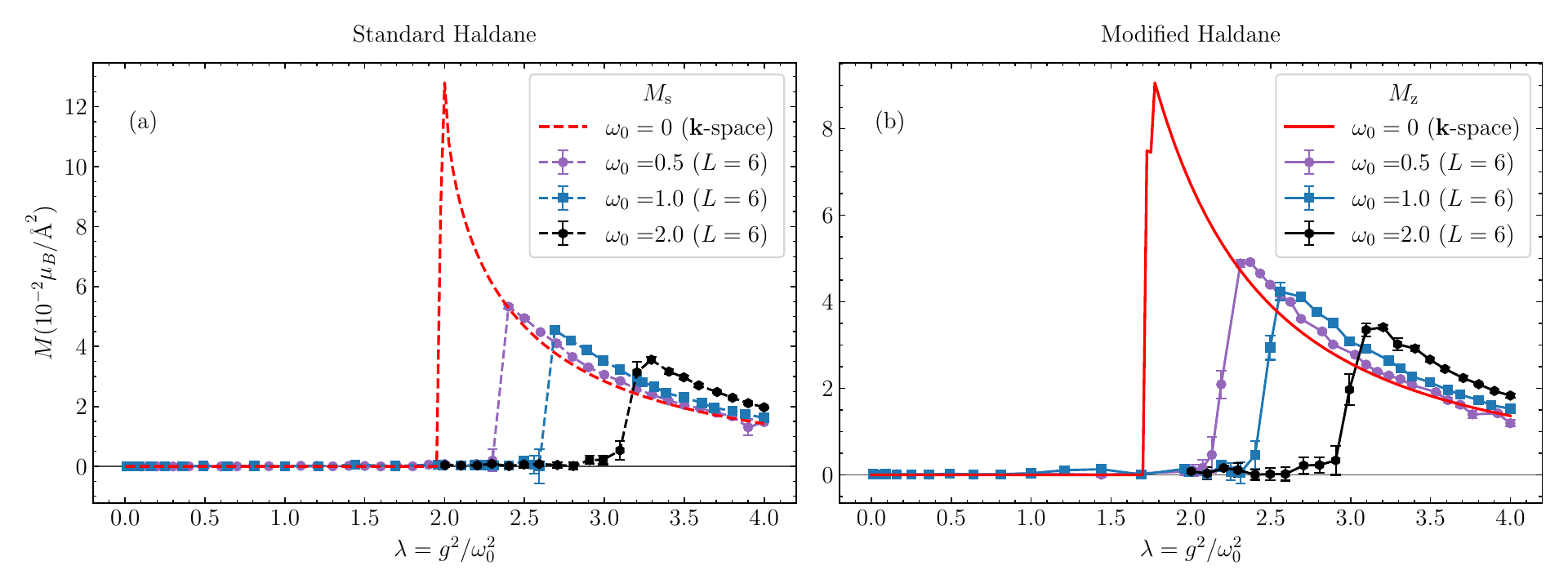}
    \caption{The staggered (a) and total (b) orbital magnetization for the standard and modified Haldane models, respectively. Markers represent QMC data for $L=6$, $T/t_1=1/12$, $t_2/t_1 = 0.2$ and $\omega_0/t_1=\{0.5,1.0,2.0 \}$. Red lines indicate results for the adiabatic $\omega_0\to 0$ limit, computed with the momentum space formulation.
    }
    \label{fig:mag_freq_eff}
\end{figure}

The adiabatic limit strengthens the charge-order parameter and reduces the critical coupling, $\lambda_c$, required to induce charge order. Here we also explore the effects of the phonon frequencies on the orbital magnetization. Figure~\ref{fig:mag_freq_eff} shows QMC results for finite frequency and $L=6$ against the $\bf{k}$-space formulation at $\omega_0\to 0$. As expected, $\lambda_c$ shifts to lower values as $\omega_0$ decreases. 

For a fixed and large value of $\lambda$, the finite magnetization component of each model slightly increases with $\omega_0$ as the CDW order becomes weaker. The opposite occurs as one increases $g/t_1$ for fixed $\omega_0$. The maximum value of the magnetization, on the other hand, is smaller for larger frequencies. As discussed in the main text, the orbital magnetization is controlled by a fine interplay between the charge imbalance (which enables a finite $M$) and the kinetic energy (which seems to control its magnitude, as it increases with $t_2/t_1$). Therefore, the adiabatic limit seems to provide the best situation for creating a larger orbital magnetization. From this analysis, we also gain additional evidence that the proposed approach for computing the orbital magnetization is indeed consistent, not only between QMC and MFT, but also between the real-space and $\bf{k}$-space formulations.

\section{EXACT DIAGONALIZATION IN THE ANTIADIABATIC LIMIT}

For $\omega_0\to\infty$ at fixed $\lambda = g^2/\omega_0^2$, the phonons mediate an instantaneous on-site attraction, and the Haldane-Holstein model reduces to the Haldane-Hubbard model, the electronic part of Eq.~(\ref{Htot}) plus Eq.~(\ref{Hu}), with $U=-\lambda$ \cite{Costa2021}. We solve this limit, opposite to the adiabatic one of the End Matter, by exact diagonalization (ED).

Since the NNN hopping is purely imaginary and connects sites of the same sublattice, both models then commute with the $\eta$-pairing operators $\hat\eta^{+} = \sum_{\iv}\xi_{\iv}\,\hat c^\dagger_{\iv\uparrow}\hat c^\dagger_{\iv\downarrow}$ and $\hat\eta^{-}=(\hat\eta^{+})^\dagger$ \cite{Yang1989,Zhang1990}, which makes staggered CDW and uniform $s$-wave pairing correlations degenerate in $\eta$-singlet states. Consistent with $\eta$-singlet ground states, we find $P_s=S_c/2$ to within $10^{-8}$, where $P_s = N^{-1}\sum_{\iv,\jv}\langle \hat\Delta^\dagger_{\iv}\hat\Delta_{\jv}\rangle$ is the pair structure factor and $\hat\Delta_{\iv}=\hat c_{\iv\downarrow}\hat c_{\iv\uparrow}$. A finite $\omega_0$ lifts this degeneracy in favor of CDW order \cite{Scalettar1989b}.

We use two periodic clusters that have the full point-group symmetry of the honeycomb lattice and contain the $K$ and $K^\prime$ points: $L=3$ ($N=18$), and a cluster with superlattice vectors of length $2\sqrt{3}\,a$ rotated by $30^\circ$ from the primitive ones ($N=24$). For $N=24$ at half filling and $S^z=0$ [$\binom{24}{12}^2\simeq 7.3\times10^{12}$ states], we block-diagonalize using translations, the point group ($C_6$ for the standard model, $C_{3v}$ for the modified one), spin flip, and the particle-hole transformation $\hat c_{\iv\s}\to\xi_{\iv}\hat c^\dagger_{\iv\s}$, a symmetry at half filling because the NNN hopping is purely imaginary. The lowest eigenpairs of the resulting blocks, of dimension $2.5\times10^{10}$, are obtained matrix-free with the Krylov-Schur solver of SLEPc \cite{Hernandez2005} and sublattice coding \cite{Wietek2018}, to a relative residual of $10^{-10}$. We follow two blocks, both with spin-flip and particle-hole parities $s_F=s_C=+1$: the one containing the noninteracting ground state ($\Gamma$ with $C_6$ angular momentum $m=2$ for the standard model, $K^\prime$ with $A_1$ for the modified one) and the totally symmetric block at $\Gamma$. The lowest states of four other blocks, computed at $|U|=7t_1$, lie higher in energy. For $N=18$, we obtain the ground state in every momentum sector for $0\le|U|/t_1\le 10$; on this cluster, the two models have identical spectra.

\begin{figure}[h]
    \centering
    \includegraphics[scale = 0.6]{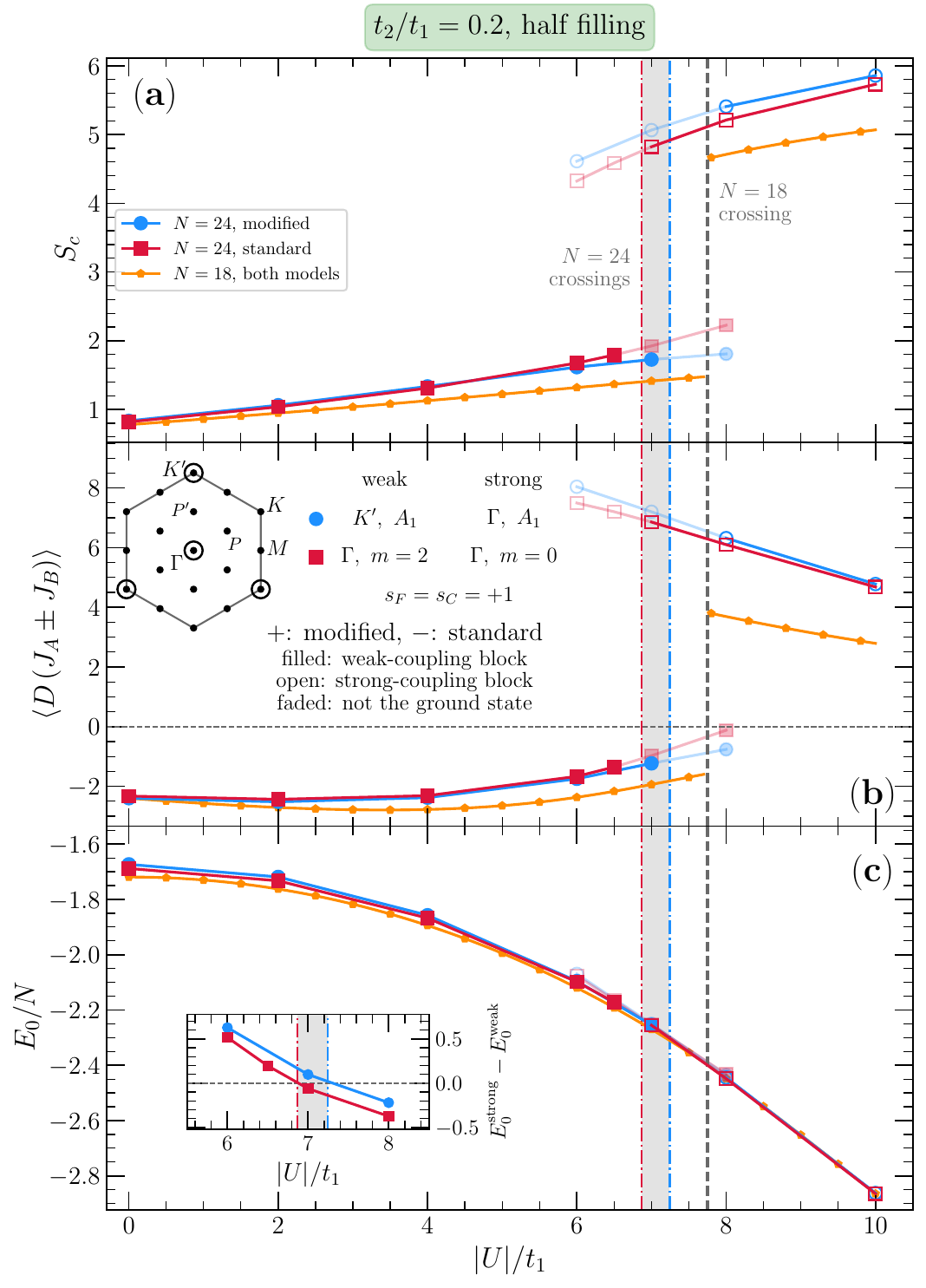}
    \caption{ED of the Haldane-Hubbard model with $U=-\lambda$, the $\omega_0\to\infty$ limit of the Haldane-Holstein model, at half filling and $t_2=0.2t_1$: (a) $S_c$, (b) the correlator of Eq.~(\ref{eq:ed_DJ}), and (c) the ground-state energy per site versus $|U|/t_1$, for $N=24$ (both models) and $N=18$ (identical for both models). For $N=24$, filled (open) symbols denote the lowest state of the weak- (strong-) coupling block, and faded symbols are not the ground state; the blocks are labeled in (b) by momentum and irreducible representation of the little group. Insets: (b) the 12 momenta of the $N=24$ cluster, with those of the two blocks circled; (c) the energy difference $E_0^{\rm {strong}}-E_0^{\rm {weak}}$ between the two blocks. Dash-dotted lines mark the $N=24$ level crossings, and the dashed line marks the $N=18$ one. $P_s=S_c/2$ is not shown.}
    \label{fig:ed_antiadiabatic}
\end{figure}

Figure~\ref{fig:ed_antiadiabatic} summarizes the results. At weak coupling, $S_c$ grows smoothly with $|U|$ within the noninteracting block. In both models and on both clusters, a level crossing [inset of Fig.~\ref{fig:ed_antiadiabatic}(c)] then moves the ground state to another symmetry sector, at $|U_c|/t_1 = 6.87$ (standard) and $7.24$ (modified) for $N=24$, and between $7.7$ and $7.8$ for $N=18$. Comparing the two blocks at the first computed coupling past each crossing, $S_c$ jumps from $1.9$ to $4.8$ (standard model, $N=24$, $|U|=7t_1$), from $1.8$ to $5.4$ (modified model, $N=24$, $|U|=8t_1$), and from $1.5$ to $4.7$ ($N=18$). This is the $T=0$, $\omega_0\to\infty$ counterpart of the first-order signatures found with DQMC at $\omega_0=t_1$ (Figs.~\ref{fig:rcdw_supp} and \ref{fig:histograms}), although clusters of this size cannot settle the order of the transition. The critical coupling $\lambda_c=|U_c|\approx 7t_1$ is well above the DQMC values at $\omega_0=t_1$, $\approx 2.6t_1$ (standard) and $2.3t_1$ (modified), consistent with $\lambda_c$ decreasing as $\omega_0$ decreases (Fig.~\ref{fig:mag_freq_eff}). Since the $N=18$ and $N=24$ values differ by $\approx 0.5t_1$ (modified) and $0.9t_1$ (standard), the $0.37t_1$ difference between the two models on $N=24$, opposite in sign to that at $\omega_0=t_1$, is not significant.

To connect with the orbital magnetization, we define the NNN bond current summed over sublattice $\gamma=A,B$,
\begin{equation}
\hat J_{\gamma} = -t_2\sum_{\langle\langle\iv,\jv\rangle\rangle\in\gamma,\,\s}\nu^{\rm H}_{\iv\jv}\,\nu^{\alpha}_{\iv\jv}\left(\hat c^\dagger_{\iv\s}\hat c_{\jv\s}+\text{H.c.}\right),
\tag{S2}\label{eq:ed_J}
\end{equation}
where the two sign factors play different roles. For a purely imaginary hopping, the current on bond $\iv\jv$ in model $\alpha$ is proportional to $\nu^{\alpha}_{\iv\jv}(\hat c^\dagger_{\iv\s}\hat c_{\jv\s}+\text{H.c.})$, while $\nu^{\rm H}_{\iv\jv}$ orients every bond as in the standard model, so that currents circulating in the same sense add. Each factor changes sign under $\iv\leftrightarrow\jv$, and only their product makes each term independent of how the bond is labeled. On a finite cluster, the particle-hole transformation maps $\hat D=\sum_{\iv}\xi_{\iv}\hat n_{\iv}=\hat N_A-\hat N_B$ to $-\hat D$ and $\hat J_\gamma$ to $-\hat J_\gamma$, so $\langle \hat D\rangle=\langle\hat J_\gamma\rangle=0$, the counterpart of $M_A=M_B=0$ without CDW order. The lowest-order invariants coupling charge order and currents are
\begin{equation}
\langle \hat D\,(\hat J_A\pm\hat J_B)\rangle,
\tag{S3}\label{eq:ed_DJ}
\end{equation}
with $+$ ($-$) for the modified (standard) model; the other combination vanishes by symmetry, as $M_s$ ($M_z$) does in DQMC. With broken sublattice symmetry, $\hat D\to\pm D_0$, Eq.~(\ref{eq:ed_DJ}) becomes $D_0\langle\hat J_A\pm\hat J_B\rangle$, the net (modified) or staggered (standard) loop current behind $M_z$ or $M_s$. With the conventions of the main text, $\nu^{\rm H}_{\iv\jv}\nu^{\alpha}_{\iv\jv}=-1$ only on sublattice $B$ of the modified model, so in both models Eq.~(\ref{eq:ed_DJ}) equals $-t_2\langle\hat D(\hat K_A-\hat K_B)\rangle$, with $\hat K_\gamma=\sum_{\langle\langle\iv,\jv\rangle\rangle\in\gamma,\s}(\hat c^\dagger_{\iv\s}\hat c_{\jv\s}+\text{H.c.})$; the two models differ only through their ground states.

Figure~\ref{fig:ed_antiadiabatic}(b) shows these correlators. They are negative at weak coupling and rise toward zero as the crossing is approached. At the crossing, they change sign and jump to large positive values: from $-1.0$ to $+6.9$ (standard model, $N=24$, $|U|=7t_1$), from $-0.8$ to $+6.3$ (modified model, $N=24$, $|U|=8t_1$), and from $-1.6$ to $+3.8$ ($N=18$). Beyond the crossing, they decrease while $S_c$ keeps growing, to $\approx 4.8$ at $|U|=10t_1$ in both models on $N=24$ and to $2.8$ on $N=18$. Orbital currents tied to the charge order thus appear abruptly at the transition and are then suppressed as the charge order saturates and Pauli-blocks the NNN hopping, mirroring $M_s$ and $M_z$ in Fig.~\ref{fig:mag_and_scdw_vs_g}(a,b).

\section{Non-Interacting Haldane models in the presence of a sublattice potential}

\begin{figure}[h]
    \centering
    \includegraphics[scale= 0.5]{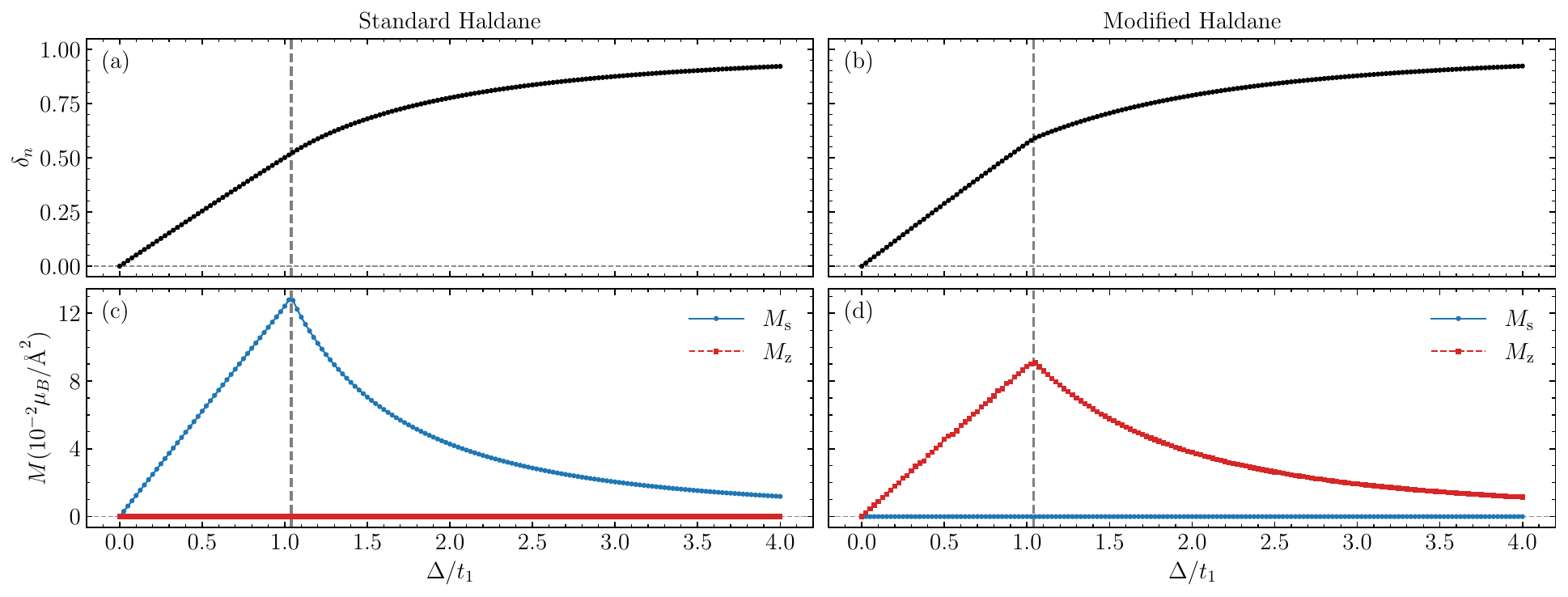}
    \caption{Non-interacting results for the charge imbalance $\delta_n$ (a)–(b) and the orbital magnetization components $M_z$ and $M_s$ (c)–(d) in the standard and modified Haldane models under a static sublattice potential $\Delta$. The vertical dashed lines indicate the peak positions of the respective components, which coincide with the analytical threshold $\Delta=3\sqrt{3}t_2$ corresponding to the topological phase transition (global gap opening) in the standard (modified) model. Here we set $t_2=0.2t_1$ and $\mu=0$.}
    \label{fig:sublattice_potential}
\end{figure}

To compare the effects of the \textit{el-ph} coupling with those of a static sublattice potential, we add $H^\prime= \Delta\sum_{\bf i}\xi_{\bf i}n_{\bf i}$ to the non-interacting standard and modified Haldane Hamiltonians \cite{Saati2026, Lage2026}. Figure \ref{fig:sublattice_potential} summarizes the result for $t_2 = 0.2t_1$ and $g=0$. For both models, any finite $\Delta$ leads to a non-zero charge imbalance, so there is always a charge order in the non-interacting system. The same holds for the total (staggered) orbital magnetization component $M$ in the modified (standard) model. In both cases, the peak in the dominant orbital magnetization component separates two distinct phases: a Chern insulator and a band insulator in the standard model, and a metal and a band insulator in the modified model. The main difference is that, upon introducing a sublattice potential, both $\delta_n$ and $M$ are finite for any value of $\Delta$, whereas with the \emph{el-ph} coupling $g$, the charge imbalance and orbital magnetization become finite only above a critical value $g_c$. Indeed, the \emph{el-ph} coupling \emph{spontaneously breaks} sublattice symmetry of the Haldane–Holstein models through a phase transition to a CDW phase, whereas the $H^\prime$ term explicitly breaks this symmetry even in the non-interacting models.

\end{document}